\documentclass[11pt,letterpaper]{article}
\usepackage[hmargin=.9in,vmargin=.8in]{geometry}
\usepackage{amsmath,amssymb,amsthm,microtype,needspace}
\usepackage{xcolor,tikz}
\definecolor{paperlink}{RGB}{0,0,114}
\usepackage{subcaption}
\usepackage[colorlinks=true,linkcolor=paperlink,citecolor=paperlink,urlcolor=paperlink]{hyperref}
\hypersetup{
  pdftitle={Feedback Can Increase Capacity of a DMC with One-Step State Lookahead at the Encoder},
  pdfauthor={Abhiram Gorle, Matthew Ho, and Tsachy Weissman}
}
\newtheorem{theorem}{Theorem}
\newtheorem{lemma}{Lemma}
\newtheorem{corollary}{Corollary}
\newcommand{\nf}{\mathrm{nf}}
\newcommand{\fb}{\mathrm{fb}}
\newcommand{\E}{\mathbb E}
\newcommand{\given}{|}
\makeatletter
\renewcommand{\@seccntformat}[1]{\csname the#1\endcsname.\quad}
\makeatother
\begin{document}

\begin{center}
{\Large\bfseries Feedback Can Increase Capacity of a DMC\\
with One-Step State Lookahead at the Encoder\par}
\smallskip
Abhiram Gorle, Matthew Ho, Tsachy Weissman\\
\texttt{abhiramg@stanford.edu, matthho@stanford.edu, tsachy@stanford.edu} \\
Department of Electrical Engineering, Stanford University
\par\smallskip
December 18, 2026
\end{center}

\begin{abstract}
\noindent
For a discrete memoryless channel (DMC) with i.i.d.\ states, noiseless output feedback leaves capacity unchanged with causal or fully noncausal state information at the encoder. We show that feedback can increase capacity when the encoder accesses each state one use in advance. In the binary channel we consider, a coin toss determines at each use whether the output is the input bit or the current state bit. All state bits and coin tosses are fair and mutually independent. Without feedback, ignoring the states achieves the capacity, which is \(1-h(1/4)\) bits per use, where \(h\) is the binary entropy function. With unit-delay feedback, Shemuel, Sabag, and Permuter previously achieved the higher rate \([1-h(1/8)]/2\) bits per use. We prove that this rate is optimal. When feedback is delayed by two or more channel uses, we also show that capacity returns to the no-feedback value.

\end{abstract}

\section{Introduction}
\textit{Consider a discrete memoryless channel (DMC) with i.i.d.\ states. If the encoder accesses each state one use in advance, can noiseless output feedback increase capacity?}

Shannon~\cite{shannon} characterizes capacity when the encoder accesses each state as it occurs. At the other extreme, Gel’fand and Pinsker~\cite{gp} characterize capacity when the encoder knows the entire state sequence in advance. In neither case does feedback increase capacity~\cite{mw}. For a fixed finite lookahead, Weissman and El Gamal~\cite[Theorem~8]{weg} derive finite-block upper and lower bounds that converge to the no-feedback capacity. They also ask whether feedback can increase capacity when the lookahead is finite and positive~\cite[Sec.~VII]{weg}.

We study this question for the \emph{i.i.d.\ ZS-channel} of Shemuel, Sabag, and Permuter~\cite{ssp} that we describe next. Consider a binary channel with independent and fair state bits. At each use, an independent fair coin determines whether the channel outputs the input bit or the current state bit. Depending on whether the state is zero or one, the channel behaves as a Z-channel or an S-channel, respectively, as shown in Fig.~\ref{fig:zs-law}.

Shemuel et al.~\cite{ssp} show that the capacity with causal state information at the encoder is \(1-h(1/4)\), where \(h\) denotes binary entropy in bits. With one-step lookahead and noiseless output feedback, they achieve the higher rate \([1-h(1/8)]/2\). Their result leaves open whether the same rate can be achieved with one-step lookahead alone.

We show that, without feedback, one-step lookahead leaves capacity at the causal value $1-h(1/4)$. Together with their achievable rate, this establishes a strict feedback gain and answers the question of Weissman and El Gamal~\cite{weg}. We further prove that $[1-h(1/8)]/2$ is the capacity with unit-delay feedback and that the gain vanishes when feedback is delayed by two or more channel uses.

Permuter, Asnani, and Weissman~\cite[Sec.~I, Fig.~2]{paw} also establish a feedback gain for a channel with the same conditional transition law. In their example, the decoder feeds back both the current output and the state for the next channel use. In our setting, the encoder already knows the next state, with or without feedback, and the decoder observes only the channel outputs.

To see why the timing of feedback matters, suppose the encoder sends the second state bit on the first use. The decoder then receives a noisy observation of the state that will govern the second use. The encoder already knows this state. What it learns from feedback is which bit the decoder received. With unit-delay feedback, the encoder can use that bit as its second input.

This example also illustrates the difficulty in proving the converses. Even without feedback, the first output can make the second more predictable. In fact, if the encoder simply sends zero on the second use, the conditional entropy of the second output given the first falls below the causal lower bound $h(1/4)$. The first output, however, contributes a full bit of entropy. Whether the reduction on the second use offsets the increase on the first depends on how the encoder chooses its second input.

Both converses account for this tradeoff over an entire block. Following the potential method of amortized analysis~\cite[Sec.~2]{tarjan}, we add the expected change in a potential function to the conditional output entropy at each use. In both converses, the potential returns to its initial value at the end of the block, so these corrections sum to zero. Without feedback (Section~\ref{sec:nf}), the potential tracks whether the input depends on the next state. With feedback (Section~\ref{sec:fb}), we construct a concave piecewise-linear function of the current state posterior given the message and past outputs. We choose this function so that the one-step entropy bound is tight on both uses of the optimal pairwise scheme.

\section{Model and main result}
\label{sec:model}
We write \(S^k=(S_1,\ldots,S_k)\) and use the same convention for other sequences. Prefixes of nonpositive length are empty. All logarithms are to base two.

\begin{figure}[!ht]
\centering
\renewcommand{\thesubfigure}{(\alph{subfigure})}
\begin{tikzpicture}[
  x=1pt,y=1pt,font=\small,>=stealth,
  every node/.style={inner sep=1.8pt},
  block/.style={draw,minimum height=23pt,minimum width=52pt},
  bit/.style={circle,draw,minimum size=14pt,inner sep=0pt},
  feedback/.style={->,dash pattern=on 3pt off 2pt}]

  \node[block] (encoder) at (54,0) {Encoder};
  \node[block,minimum width=62pt] (channel) at (144,0) {ZS-channel};
  \node[block] (decoder) at (234,0) {Decoder};
  \draw[->] (-4,0) -- node[above] {$M$} (encoder);
  \draw[->] (encoder) -- node[above] {$X_i$} (channel);
  \draw[->] (channel) -- node[above] {$Y_i$} (decoder);
  \draw[->] (decoder) -- node[above] {$\widehat M$} (288,0);

  \node (states) at (94,48) {$S^n$};
  \draw (states.south) -- (94,37);
  \fill (94,37) circle (1.15pt);
  \draw[->] (94,37) -| node[pos=.73,right] {$S^{k_i}$} (encoder.north);
  \draw[->] (94,37) -| node[pos=.73,right] {$S_i$} (132,11.5);
  \node at (156,48) {$D_i$};
  \draw[->] (156,41) -- (156,11.5);

  \fill (191.5,0) circle (1.25pt);
  \node[draw,minimum width=47pt,minimum height=17pt]
    (delay) at (144,-36) {Unit delay};
  \draw[feedback] (191.5,0) |- (delay.east);
  \draw[feedback] (delay.west) -|
    node[pos=.25,above=1pt] {$Y^{i-1}$} (encoder.south);

  \node at (144,-57)
    {\phantomsubcaption\label{fig:zs-model}\thesubfigure};

  \foreach \offset/\state in {313/0,405/1}{
    \begin{scope}[shift={(\offset,0)}]
      \node at (29,48) {$S_i=\state$};
      \node at (0,30) {$X_i$};
      \node at (58,30) {$Y_i$};
      \node[bit] (x0) at (0,15) {$0$};
      \node[bit] (x1) at (0,-27) {$1$};
      \node[bit] (y0) at (58,15) {$0$};
      \node[bit] (y1) at (58,-27) {$1$};

      \ifnum\state=0\relax
        \draw[->] (x0) -- node[above] {$1$} (y0);
        \draw[->] (x1) -- node[below] {$1/2$} (y1);
        \draw[->] (x1) -- (y0);
        \node at (42,-10) {$1/2$};
      \else
        \draw[->] (x0) -- node[above] {$1/2$} (y0);
        \draw[->] (x1) -- node[below] {$1$} (y1);
        \draw[->] (x0) -- (y1);
        \node at (42,-2) {$1/2$};
      \fi
    \end{scope}
  }

  \node at (388,-57)
    {\phantomsubcaption\label{fig:zs-law}\thesubfigure};

\end{tikzpicture}%
\caption{The i.i.d.\ ZS-channel with one-step state lookahead.
(a)~The encoder observes $S^{k_i}$, where $k_i=\min\{i+1,n\}$,
and, with feedback, the past outputs $Y^{i-1}$ (dashed path).
The decoder observes only $Y^n$.
(b)~The conditional Z- and S-channels corresponding to $S_i=0$
and $S_i=1$, respectively.}
\label{fig:zs-channel}
\end{figure}
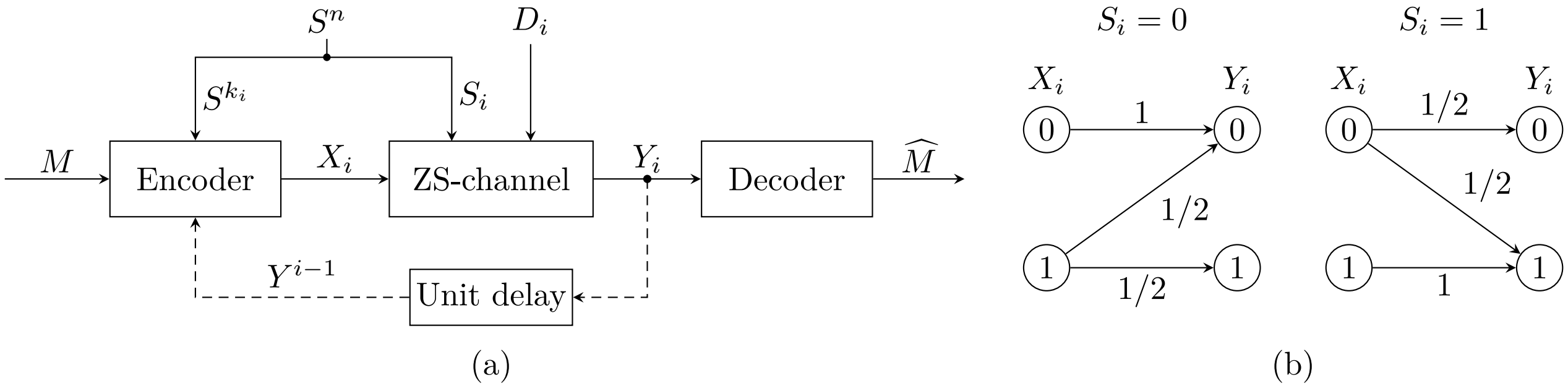

\noindent
Consider a block of \(n\) channel uses. Let \(S_1,\ldots,S_n\) denote the state bits and \(D_1,\ldots,D_n\) the selector bits. All \(2n\) bits are mutually independent and fair. For binary input \(X_i\), the output \(Y_i\) is given by
\[
Y_i=
\begin{cases}
X_i, \text{ } D_i=1,\\
S_i, \text{ } D_i=0.
\end{cases}
\]
As shown in Fig.~\ref{fig:zs-law}, the channel is a Z-channel when \(S_i=0\) and an S-channel when \(S_i=1\).

\noindent
Let \(M\) be uniformly distributed over a finite message set \(\mathcal M_n\), independently of the states and selectors.

\noindent
The encoder has one-step state lookahead. Before choosing \(X_i\), it observes \(S^{k_i}\), where \(k_i=\min\{i+1,n\}\). With unit-delay noiseless output feedback, the encoder also observes \(Y^{i-1}\). For a deterministic encoder, the inputs are
\[
X_i=
\begin{cases}
f_i(M,S^{k_i}), & \text{without feedback},\\
f_i(M,S^{k_i},Y^{i-1}), & \text{with feedback}.
\end{cases}
\]

\noindent
The decoder \(\phi_n\) estimates \(M\) from \(Y^n\) alone, with average error probability \mbox{\(P_e^{(n)}=\Pr(\phi_n(Y^n)\ne M)\)}. It suffices to consider deterministic encoders. Suppose the encoder uses a private random seed independent of \(M,S^n,D^n\). Each value of the seed specifies a deterministic strategy. With the decoder fixed, \(P_e^{(n)}\) is the average of the error probabilities of these strategies, so at least one has error probability at most \(P_e^{(n)}\).

\noindent
A rate \(R\) is achievable if there exists a sequence of codes, one for each blocklength \(n\), such that
\[
P_e^{(n)}\to0
\text{ and }
\liminf_{n\to\infty}\frac1n\log_2|\mathcal M_n|\ge R.
\]
\noindent
The capacity in each setting is the supremum of achievable rates. We denote the capacities without and with noiseless output feedback by \(C_1^{\mathrm{nf}}\) and \(C_1^{\mathrm{fb}}\), respectively.

\noindent
For use in the converses, let \(S_{n+1}\) be an additional fair bit independent of \((M,S^n,D^n)\). The encoder never observes \(S_{n+1}\). Allowing the encoder to observe \(S_{n+1}\) on the final use would not change capacity, since this independent bit could be generated using private randomness.

\Needspace{9\baselineskip}
\begin{theorem}\label{thm:capacity}
For the i.i.d.\ ZS-channel with one-step state lookahead at the encoder, the capacities without and with noiseless output feedback are
\[
\begin{aligned}
C_1^{\mathrm{nf}}&=1-h(1/4)\approx0.18872,\\
C_1^{\mathrm{fb}}&=\frac{1-h(1/8)}{2}\approx0.22822,
\end{aligned}
\]
respectively, in bits per channel use.\footnote{Sections~\ref{sec:ach}--\ref{sec:fb} and Appendix~\ref{app:local} give the full proof. We have also formalized both capacity formulas and the strict feedback gain in Lean. The \href{https://github.com/sunfishho/DMC-lookahead-results/blob/fda68704ca66e2b7672f184536c6b98fd6c23052/formalization/ZSCapacities.lean}{formalization} and \href{https://github.com/sunfishho/DMC-lookahead-results/blob/fda68704ca66e2b7672f184536c6b98fd6c23052/formalization/comparator/verification.md\#binary-zs-channel-replay}{verification record} are maintained in the GitHub repository at \mbox{\url{https://github.com/sunfishho/DMC-lookahead-results}}.}
\end{theorem}
\noindent
The resulting feedback gain is
\begin{equation}
 0 < C_1^{\fb}-C_1^{\nf}
 = \frac{1}{16}\log_2\!\left(\frac{7^7}{3^{12}}\right)
 \approx 0.03950 \text{ bits per use}.
 \label{eq:gain}
\end{equation}
For comparison, let \(C_0^{\mathrm{nf}}\) and \(C_0^{\mathrm{fb}}\) denote the capacities without and with noiseless output feedback, respectively, when the encoder observes the states causally (\(k_i=i\)). Then
\[
 \boxed{C_0^{\nf} = C_0^{\fb} = C_1^{\nf} < C_1^{\fb}} .
\]
Both converses rely on lower bounds on the conditional output entropy \(H(Y^n| M)\). By Fano's inequality and \(H(Y^n)\le n\), any blocklength-\(n\) code with average error probability \(P_e^{(n)}\) satisfies
\begin{equation}
 (1 - P_e^{(n)})\log_2|\mathcal M_n| \ \le\ n - H(Y^n\given M) + 1 .
 \label{eq:fano}
\end{equation}
Consequently, if every code satisfies \(H(Y^n\given M)\ge n\alpha\), then capacity is at most \(1-\alpha\).

\noindent
For a causal encoder, \(Y^{i-1}\) is a function of \((M,S^{i-1},D^{i-1})\). Thus, \(S_i\) is independent of \((M,Y^{i-1})\), even in the presence of feedback. By the channel law and the independence of \(D_i\) from \((M,Y^{i-1},X_i,S_i)\),
\[
\begin{aligned}
\Pr(Y_i=1| M,Y^{i-1})
&=\frac14+\frac12\Pr(X_i=1\given M,Y^{i-1})\\
&\in[1/4,3/4].
\end{aligned}
\]
By symmetry and concavity of \(h\), we obtain \(H(Y_i| M,Y^{i-1})\ge h(1/4)\). Summing over \(i\) and applying~\eqref{eq:fano} gives \(C_0^{\mathrm{fb}}\le1-h(1/4)\). Ignoring the states achieves this rate without feedback (Section~\ref{sec:ach}), establishing \(C_0^{\mathrm{nf}}=C_0^{\mathrm{fb}}=1-h(1/4)\).

\noindent
With one-step lookahead, however, \(S_i\) need not be independent of \((M,Y^{i-1})\). For \(i\ge2\), the encoder already knows \(S_i\) when choosing \(X_{i-1}\), so \(Y_{i-1}\) can reveal information about the current state.

\section{Achievability}\label{sec:ach}
Without feedback, ignoring the state sequence induces a discrete memoryless channel (DMC). Since \(Y_i\ne X_i\) if and only if \(D_i=0\) and \(S_i\ne X_i\), this is a binary symmetric channel (BSC) with crossover probability \(1/4\). Coding over this channel achieves \(1-h(1/4)\) bits per use.

\Needspace{10\baselineskip}
\noindent
With feedback, we code over pairs of channel uses to attain the rate \([1-h(1/8)]/2\) established by Shemuel, Sabag, and Permuter~\cite{ssp}. For each coded bit \(u\in\{0,1\}\), we choose the inputs so that \(Y_1\oplus Y_2=u\) whenever at least one of the two selectors chooses the input. To this end, the encoder sends
\[
X_1=S_2\oplus u,
\text{ }
X_2=Y_1\oplus u,
\]
using one-step lookahead for \(X_1\) and feedback for \(X_2\). Here, \(\oplus\) denotes addition modulo two.
\noindent
The decoder computes the parity \(Y_1\oplus Y_2\). If \(D_2=1\), then
\[
Y_1\oplus Y_2=Y_1\oplus X_2=u.
\]
If \(D_2=0\) and \(D_1=1\), then
\[
Y_1\oplus Y_2=X_1\oplus S_2=u.
\]
The parity can therefore differ from \(u\) only when \(D_1=D_2=0\), an event with probability \(1/4\). In this case, the parity \(S_1\oplus S_2\) is a fair bit independent of \(u\). Thus, for either value of \(u\),
\[
\Pr(Y_1\oplus Y_2\ne u)=\frac14\cdot\frac12=\frac18.
\]

\noindent
Since disjoint pairs use independent states and selectors, parity errors occur independently across pairs. The resulting discrete memoryless channel (DMC) from coded bits to output parities is a BSC with crossover probability \(1/8\). By the channel coding theorem, any rate below \(1-h(1/8)\) bits per pair is achievable. Since each pair occupies two channel uses, this gives an achievable rate of \([1-h(1/8)]/2\) bits per channel use. For odd blocklengths, the encoder sends a fixed bit on the last use and the decoder ignores the corresponding output.

\Needspace{11\baselineskip}
\section{Converse without Feedback}\label{sec:nf}

Consider a no-feedback code of blocklength \(n\). By~\eqref{eq:fano}, it suffices to show that
\[
H(Y^n| M)\ge nh(1/4).
\]
Fix \(M=m\) and suppress this conditioning until we average over the message. Each \(X_i\) is then a deterministic function of \(S^{i+1}\).
The causal-state argument in Section~\ref{sec:model} relies on the fact that \(S_i\) remains fair given \((M,Y^{i-1})\). With one-step lookahead, however, \(X_{i-1}\) can depend on \(S_i\) for \(i\ge2\). Consequently, \(Y_{i-1}\) can reveal information about \(S_i\), and \(H(Y_i\given Y^{i-1})\) can fall below \(h(1/4)\).

For example, consider two channel uses and take \(X_1=S_2\) and \(X_2=0\). The channel from \(S_2\) to \(Y_1\) is a BSC with crossover probability \(1/4\). Since \(S_2\) is fair, so is \(Y_1\). Moreover, since \(X_2=0\), we have
\[
\begin{aligned}
\Pr(Y_2=1\given Y_1=y)
&=\frac12\Pr(S_2=1\given Y_1=y)\\
&=
\begin{cases}
1/8,&y=0,\\
3/8,&y=1.
\end{cases}
\end{aligned}
\]
By strict concavity of \(h\),
\[
H(Y_2\given Y_1)
=\frac12\bigl[h(1/8)+h(3/8)\bigr]
<h(1/4).
\]
In this example, the reduction in \(H(Y_2\given Y_1)\) is more than offset by the increase in \(H(Y_1)\) to one bit. Both effects arise from the dependence of \(X_1\) on \(S_2\).
\subsection{One-step entropy bound}
\noindent
For \(1\le i<n\), let \(A_i\) indicate whether flipping \(S_{i+1}\) while holding \(S^i\) fixed changes \(X_i\). That is,
\[
 A_i:=\mathbf 1\{f_i(m,S^i,0)\ne f_i(m,S^i,1)\}.
\]
Thus, \(A_i\) is a function of \(S^i\). We set \(A_0=0\). Since the encoder does not observe \(S_{n+1}\), we also set \(A_n=0\).
The following lemma quantifies this tradeoff for an arbitrary no-feedback code.

\begin{lemma}[One-step entropy bound without feedback]\label{lem:nf}
Let \(c:=1-h(1/4)\). For each fixed message, every no-feedback encoder satisfies
\begin{equation}
 H(Y_i\given Y^{i-1}) \ \ge\ h(1/4) + c\bigl(\E A_i - \E A_{i-1}\bigr)
 \qquad (1\le i\le n).
 \label{eq:nf}
\end{equation}
\end{lemma}
\noindent
In the two-use example, \(A_1=1\) and \(Y_1\) is fair, so the bound holds with equality on the first use.

\begin{proof}
Fix \(i\in\{1,\ldots,n\}\). With one-step lookahead, \(Y^{i-2}\) is independent of \(S_i\), whereas \(Y_{i-1}\) may depend on \(S_i\) for \(i\ge2\). Let
\[
W_i=(S^{i-1},D^{i-2}),
\]
where prefixes of nonpositive length are empty. For \(j\le i-2\), \(Y_j\) is a function of \((S^{j+1},D_j)\), so \(W_i\) determines \(Y^{i-2}\). For \(i\ge2\), we leave \(D_{i-1}\) out of \(W_i\) so that \(Y_{i-1}\) remains a noisy observation of \(S_i\) whenever \(A_{i-1}=1\). Conditioning on \(W_i\) gives
\[
\begin{aligned}
H(Y_i\given Y^{i-1})
&\ge H(Y_i\given Y^{i-1},W_i)=H(Y_i\given Y_{i-1},W_i),
\end{aligned}
\]
where we set \(Y_0=0\).
Now, fix a realization \(W_i=w\) and write
\[
 Z=Y_{i-1},\quad S=S_i,\quad T=S_{i+1},\quad Y=Y_i.
\]
Under this conditional law, the bits \(S,T,D_i\), together with \(D_{i-1}\) when \(i\ge2\), remain independent and fair. Consider first \(i\ge2\). At time \(i-1\), the encoder observes the states through \(S_i\). Since \(W_i\) fixes \(S^{i-1}\), only \(S_i=S\) remains random among these states. We may therefore write \(X_{i-1}=v(S)\) for some Boolean function \(v\). Writing \(b=S_{i-1}\), the channel law gives
\[
 Z=
 \begin{cases}
 v(S), & D_{i-1}=1,\\
 b, & D_{i-1}=0.
 \end{cases}
\]
For \(i=1\), take \(v\equiv0\) and \(b=0\). Then \(Z=Y_0=0\) for either outcome of an auxiliary independent fair selector.

\noindent
The current input has the form \(X_i=f(S,T)\). Since the encoder receives no feedback, the same function \(f\) applies for every possible value of \(Z\). Since \(W_i\) fixes \(S^{i-1}\), it also fixes \(A_{i-1}\). Define
\[
 q:=A_{i-1}=\mathbf 1\{v(0)\ne v(1)\},\text{ } t:=\mathbb E[A_i\given W_i=w].
\]
Since \(S\) is fair, \(t\) is the fraction of nonconstant rows of \(f\). Applying Lemma~\ref{lem:local} of Appendix~\ref{app:local} gives
\begin{equation}
 H(Y\given Z) \ \ge\ h(1/4) + c(t - q) .
 \label{eq:local}
\end{equation}

\noindent
Averaging over \(W_i\) and using the law of iterated expectations, we obtain
\[
\begin{aligned}
H(Y_i\given Y_{i-1},W_i)
&\ge h(1/4)+c\bigl(\mathbb E A_i-\mathbb E A_{i-1}\bigr).
\end{aligned}
\]
Combining this with the initial conditioning inequality proves~\eqref{eq:nf}.
\end{proof}

\noindent
For each message \(m\), summing~\eqref{eq:nf}
over $i$ and applying the chain rule gives
\begin{align*}
H(Y^n)
&=\sum_{i=1}^n H(Y_i\given Y^{i-1})\ge nh(1/4)+c(\E A_n-\E A_0)=nh(1/4),
\end{align*}
where the correction terms telescope and $A_0=A_n=0$.
Averaging over \(M\) yields
\[
H(Y^n\given M)\ge nh(1/4).
\]
It follows from~\eqref{eq:fano} that $C_1^{\nf}\le 1-h(1/4)$.
Together with the achievable rate in Section~\ref{sec:ach},
this establishes
\[
C_1^{\nf}=1-h(1/4).
\]
\subsection{Delayed feedback}
With a delay of two channel uses, the encoder chooses \(X_i\) before observing \(Y_{i-1}\). The available feedback is precisely \(Y^{i-2}\), which we recovered from the message and \(W_i\) in the proof of Lemma~\ref{lem:nf}. We show that the same reconstruction is possible even when the earlier inputs depend on feedback.

\begin{corollary}[Delayed feedback]\label{cor:delay}
Following the delay convention of Huleihel et al.~\cite{hspk}, let \(C_{1,d}\) denote the capacity with one-step state lookahead when the encoder observes \(Y^{\max\{0,i-d\}}\) through noiseless feedback before choosing \(X_i\). For every integer \(d\ge1\),
\[
C_{1,d}=
\begin{cases}
C_1^{\mathrm{fb}},&d=1,\\
C_1^{\mathrm{nf}},&d\ge2.
\end{cases}
\]
\end{corollary}

\begin{proof}

For \(d=1\), the encoder observes \(Y^{i-1}\), so \(C_{1,1}=C_1^{\mathrm{fb}}\) by definition. For \(d\ge2\), we have
\[
C_1^{\mathrm{nf}}\le C_{1,d}\le C_{1,2},
\]
since the encoder can ignore feedback or simulate a larger delay. It therefore suffices to show that \(C_{1,2}\le C_1^{\mathrm{nf}}\). Fix a code with feedback delay two and condition on \(M=m\). With prefixes of nonpositive length taken to be empty, the encoder chooses
\[
X_i=f_i(m,S^{k_i},Y^{i-2}).
\]
For \(i<n\), let \(A_i\) indicate whether flipping \(S_{i+1}\) changes \(X_i\) when \(S^i\) and \(Y^{i-2}\) are held fixed. Set \(A_0=A_n=0\).
\noindent

Given $W_i=(S^{i-1},D^{i-2})$, we can reconstruct the feedback history $Y^{i-2}$ available at time $i$ one output at a time. Indeed, for each $j\le i-2$, we have $k_j=j+1\le i-1$, so $W_i$ contains both $S^{k_j}$ and $D_j$. By the time we reach use $j$, the feedback $Y^{j-2}$ has already been reconstructed.
The encoding rule therefore determines $X_j$, and the channel law then determines $Y_j$.

Once \(W_i\) is fixed, so is the entire feedback history available to the encoder at time \(i\). The current input therefore has the form \(X_i=f(S_i,S_{i+1})\). Since the encoder has yet to observe \(Y_{i-1}\), the same function \(f\) applies for every possible value of \(Y_{i-1}\).

For \(i\ge2\), the same reasoning gives \(X_{i-1}=v(S_i)\) for some Boolean function \(v\) determined by \(W_i\). In particular, \(W_i\) determines whether \(v\) is constant and hence determines \(A_{i-1}\). Under this conditioning, \(S_i,S_{i+1},D_i\) and, for \(i\ge2\), \(D_{i-1}\) remain independent and fair.

The local entropy bound~\eqref{eq:local} therefore applies. As in the no-feedback converse, averaging over $W_i$ and summing over $i$ gives \(H(Y^n\given M=m)\ge nh(1/4)\). Averaging over \(M\) then yields
\[
H(Y^n\given M)\ge nh(1/4).
\]
It follows from~\eqref{eq:fano} that
$C_{1,2}\le1-h(1/4)=C_1^{\nf}$.

\end{proof}

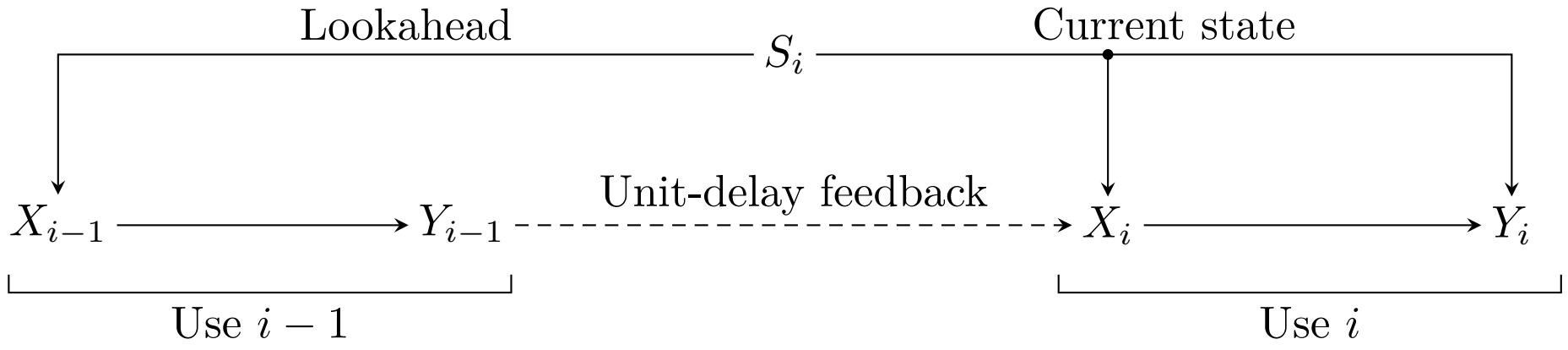
\begin{figure}[!ht]
\centering
\begin{tikzpicture}[
    x=1pt,y=1pt,font=\small,>=stealth,
    every node/.style={inner sep=2pt}]
  \node (s) at (0,38) {$S_i$};
  \node (xl) at (-162,0) {$X_{i-1}$};
  \node (yl) at (-72,0) {$Y_{i-1}$};
  \node (xr) at (72,0) {$X_i$};
  \node (yr) at (162,0) {$Y_i$};

  \draw[->] (s.west) -| node[pos=.25,above=1pt] {Lookahead} (xl.north);
  \draw[->] (s.east) -| node[pos=.25,above=1pt] {Current state} (yr.north);
  \fill (72,38) circle (1.2pt);
  \draw[->] (72,38) -- (xr.north);
  \draw[->] (xl) -- (yl);
  \draw[->,dash pattern=on 3pt off 2pt] (yl) -- node[above] {Unit-delay feedback} (xr);
  \draw[->] (xr) -- (yr);

  \foreach \leftx/\rightx/\time in {-173/-61/{i-1},61/173/i}{
    \draw[thin] (\leftx,-11) -- (\leftx,-15) -- node[below=1pt] {Use $\time$} (\rightx,-15) -- (\rightx,-11);
  }
\end{tikzpicture}%
\caption{With one-step lookahead, $S_i$ can influence $Y_{i-1}$ through $X_{i-1}$ even without feedback. The dashed arrow represents unit-delay feedback, which allows the encoder to use $Y_{i-1}$ when choosing $X_i$.}
\label{fig:feedback-timing}
\end{figure}

\section{Converse with Feedback}\label{sec:fb}
The proof of Lemma~\ref{lem:nf} relies on the fact that, given \((M,W_i)\), the same function of \((S_i,S_{i+1})\) determines \(X_i\) for every possible value of \(Y_{i-1}\). As Figure~\ref{fig:feedback-timing} illustrates, unit-delay feedback allows the encoder to adapt this function to \(Y_{i-1}\), which may itself reveal information about \(S_i\).

\noindent
To lower-bound \(H(Y^n\given M)\), we therefore track what the past outputs reveal about the current state given the message. Fix an arbitrary feedback code of blocklength \(n\). For \(1\le i\le n+1\), define
\[
P_i:=\Pr(S_i=1\given M,Y^{i-1}).
\]

\noindent
By the channel law, for \(1\le i\le n\),
\[
\begin{aligned}
\Pr(Y_i=1\given M,Y^{i-1})
&=\frac{P_i}{2}+\frac12\Pr(X_i=1\given M,Y^{i-1}).
\end{aligned}
\]
With causal state information, \(P_i=1/2\) for every \(i\). With one-step lookahead, however, \(P_i\) can depend on the past outputs. In either case, the initial and terminal posteriors satisfy
\[
P_1=P_{n+1}=\frac12,
\]
since \(S_1\) is independent of \(M\) and the auxiliary state \(S_{n+1}\) is independent of \((M,Y^n)\).

\subsection{Choice of the potential function}
Let $g=[1+h(1/8)]/2$. Since the coding scheme in Section~\ref{sec:ach} attains the rate $1-g$, it suffices by~\eqref{eq:fano} to show that every feedback code satisfies
$$
H(Y^n\given M)\ge ng.
$$
\noindent
To motivate the choice of the potential function, fix the message and consider the first pair of the scheme in Section~\ref{sec:ach} with $u=0$. As in the two-use example of Section~\ref{sec:nf}, the encoder sends $X_1=S_2$. Thus, the channel from $S_2$ to $Y_1$ is a BSC with crossover probability $1/4$. Consequently, $Y_1$ is fair and
$$
P_2=
\begin{cases}
1/4, & Y_1=0,\\
3/4, & Y_1=1.
\end{cases}
$$
In the no-feedback example, the second input was fixed at zero. With feedback, the encoder sends $X_2=Y_1$, the more likely value of $S_2$ given the first output. Hence,
\begin{align*}
\Pr(Y_2\ne Y_1\given Y_1)
&=\frac12\Pr(S_2\ne Y_1\given Y_1)=\frac18.
\end{align*}
Neither input depends on $S_3$, so $P_3=1/2$. The conditional output entropies on the two uses are therefore $1$ and $h(1/8)$, respectively, with mean $g$.

\noindent
The excess entropy above $g$ on the first use exactly offsets the deficit on the second. Moreover, the posterior returns to its initial value after the two uses. These observations suggest introducing a correction of the form $V(P_{i+1})-V(P_i)$. Since $P_1=P_{n+1}$, these corrections sum to zero for every feedback code. For the pairwise scheme, the two corrected entropies still sum to $2g$. Thus, if each is to be at least $g$, both must equal $g$. We therefore seek a potential function $V$, symmetric about $1/2$, such that the corrected entropy equals $g$ on both uses of the pair. By symmetry, $V(1/4)=V(3/4)$, so we require
\begin{align*}
1+V(1/4)-V(1/2)&=g,\\
h(1/8)+V(1/2)-V(1/4)&=g.
\end{align*}

\noindent
Since only differences of $V$ matter, we may normalize $V(1/2)=g$. Both equations then yield $V(1/4)=h(1/8)$. We will establish the one-step entropy bound for all posterior probabilities $p\in[0,1]$. To determine $V(0)$, consider the endpoint $p=0$. The constant input $X_i=0$ then produces a deterministic output and leaves the next-state posterior equal to $1/2$. Requiring equality at this endpoint gives $V(1/2)-V(0)=g$, and hence $V(0)=0$.

\medskip
Having specified the values of $V$ at $0$, $1/4$, and $1/2$, we now define $V:[0,1]\to[0,g]$ on $[0,1/2]$ by linear interpolation between the points $(0,0),  (1/4,h(1/8)), \text{ and } (1/2,g),$ then extend it to $[0,1]$ by symmetry about $1/2$. As we show below, it suffices to verify the one-step entropy bound at these three values of \(p\). To establish concavity, observe that $2^8<7^3<2^9$ implies
$$
\frac38<h(1/8)=3-\frac78\log_2 7<\frac23.
$$
Since $g=[1+h(1/8)]/2$, we have $h(1/8)<g<2h(1/8)$. The slopes of $V$ on $[0,1/4]$ and $[1/4,1/2]$ therefore satisfy
$$
4h(1/8)>4[g-h(1/8)]>0.
$$
By symmetry, the slopes are nonincreasing throughout $[0,1]$. Hence $V$ is concave and attains its maximum $g$ at $p=1/2$.

\subsection{One-step entropy bound}
The following lemma establishes that the corrected conditional
output entropy is at least $g$ for every feedback code.

\begin{lemma}[One-step entropy bound with feedback]\label{lem:fb}
Fix an arbitrary feedback code and a time \(1\le i\le n\). Condition on any realization \((M,Y^{i-1})=(m,y^{i-1})\) of positive probability, and let \(p\) denote the resulting value of \(P_i\). Under this conditional law,

\begin{equation}
 H(Y_i) + \E V(P_{i+1}) \ \ge\ g + V(p) .
 \label{eq:fb}
\end{equation}
\end{lemma}

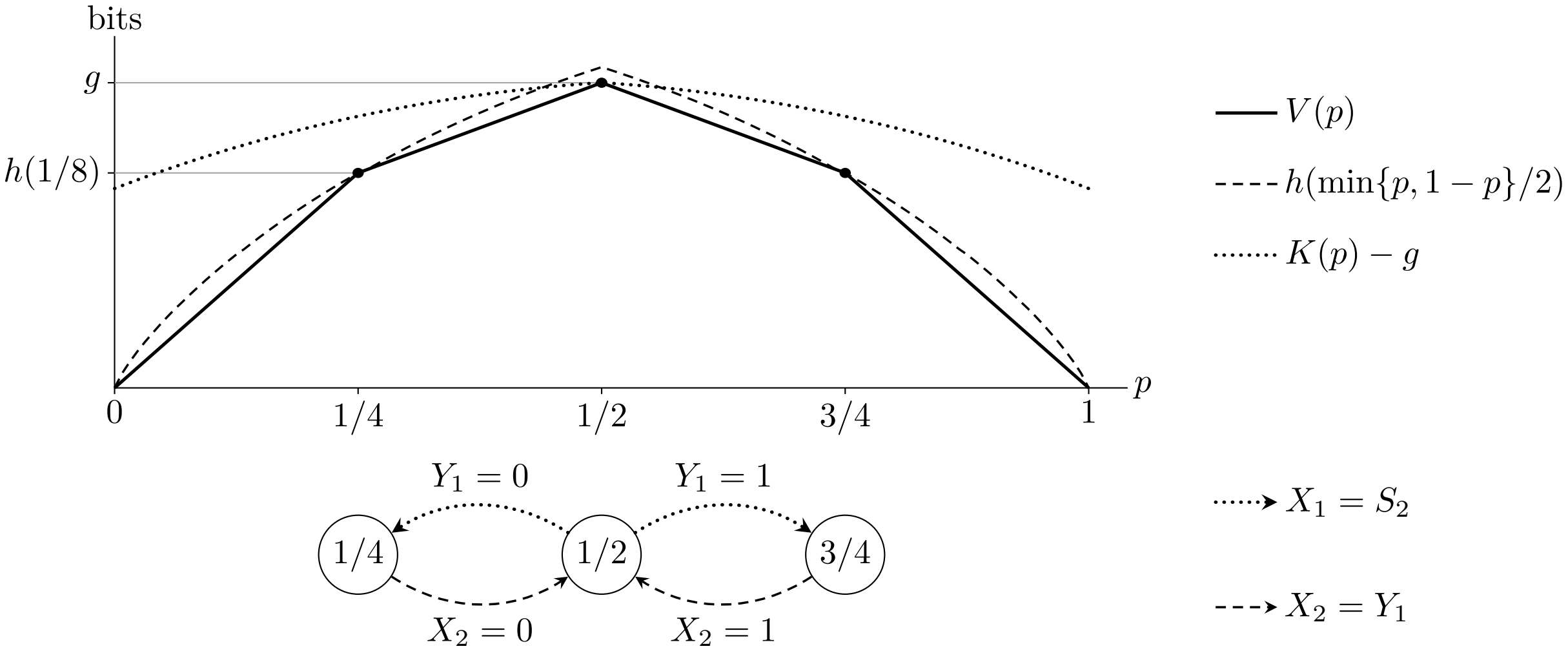
\begin{figure}[!ht]
\centering
\begin{tikzpicture}[
    x=1pt,y=1pt,yscale=0.9,font=\small,>=stealth,
    every node/.style={inner sep=1.7pt},
    potential curve/.style={line width=.95pt},
    constant curve/.style={line width=.65pt,dash pattern=on 3pt off 2pt},
    copy curve/.style={line width=1pt,dash pattern=on .1pt off 2.35pt,line cap=round},
    declare function={
      binaryentropy(\x)=-\x*ln(max(\x,0.00001))/ln(2)
        -(1-\x)*ln(max(1-\x,0.00001))/ln(2);
      pairb=binaryentropy(0.125);
      pairg=(1+pairb)/2;
      potential(\x)=min(4*pairb*min(\x,1-\x),
        pairb+4*(pairg-pairb)*(min(\x,1-\x)-0.25));
      outone(\x)=(1+2*\x)/4;
      copycost(\x)=binaryentropy(outone(\x))
        +outone(\x)*potential((1+\x)/(1+2*\x))
        +(1-outone(\x))*potential((1-\x)/(3-2*\x))-pairg;
    }]
  \pgfmathsetmacro{\heightb}{pairb}
  \pgfmathsetmacro{\heightg}{pairg}

  \begin{scope}[shift={(34,0)},x=284pt,y=128pt]
    \draw[thin] (0,.89) -- (0,0) -- (1.04,0) node[right] {$p$};
    \node[above] at (0,.89) {bits};
    \foreach \x/\tick in {0/0,.25/{1/4},.5/{1/2},.75/{3/4},1/1}
      \draw[thin] (\x,0) -- ++(0,-2pt) node[below] {$\tick$};
    \foreach \y/\tick in {\heightb/{h(1/8)},\heightg/g}
      \draw[thin] (0,\y) -- ++(-2pt,0) node[left] {$\tick$};
    \draw[thin,black!35] (0,\heightb) -- (.25,\heightb);
    \draw[thin,black!35] (0,\heightg) -- (.5,\heightg);
    \draw[constant curve] plot[domain=0:1,samples=129]
      (\x,{binaryentropy(min(\x,1-\x)/2)});
    \draw[copy curve] plot[domain=0:1,samples=129] (\x,{copycost(\x)});
    \draw[potential curve]
      (0,0) -- (.25,\heightb) -- (.5,\heightg) -- (.75,\heightb) -- (1,0);
    \foreach \x/\y in {.25/\heightb,.5/\heightg,.75/\heightb}
      \fill (\x,\y) circle[radius=1.65pt];
  \end{scope}
  \draw[potential curve] (355,89) -- (373,89) node[right] {$V(p)$};
  \draw[constant curve] (355,66) -- (373,66) node[right] {$h(\min\{p,1-p\}/2)$};
  \draw[copy curve] (355,43) -- (373,43) node[right] {$K(p)-g$};

  \begin{scope}[every node/.style={inner sep=1pt},
    posterior/.style={circle,draw,minimum size=23pt,inner sep=0pt}]
    \node[posterior] (left) at (105,-54) {$1/4$};
    \node[posterior] (middle) at (176,-54) {$1/2$};
    \node[posterior] (right) at (247,-54) {$3/4$};

    \draw[copy curve,->] (middle) to[bend right=36] (left);
    \draw[copy curve,->] (middle) to[bend left=36] (right);
    \draw[constant curve,->] (left) to[bend right=36] (middle);
    \draw[constant curve,->] (right) to[bend left=36] (middle);
    \node at (140.5,-29) {$Y_1=0$};
    \node at (211.5,-29) {$Y_1=1$};
    \node at (140.5,-79) {$X_2=0$};
    \node at (211.5,-79) {$X_2=1$};
  \end{scope}
  \draw[copy curve,->] (355,-37) -- (373,-37) node[right] {$X_1=S_2$};
  \draw[constant curve,->] (355,-71) -- (373,-71) node[right] {$X_2=Y_1$};
\end{tikzpicture}%
\caption{The one-step entropy bound~\eqref{eq:fb} requires both the dashed and dotted curves to lie on or above $V(p)$ (solid). For the pairwise scheme with $u=0$, the input $X_1=S_2$ (dotted) attains equality at $p=1/2$. The first output determines the constant input $X_2=Y_1$ (dashed), which attains equality at the resulting posterior $p=1/4$ or $3/4$. The posterior then returns to $1/2$.}
\label{fig:feedback-potential}
\end{figure}

\begin{proof}
\setlength{\abovedisplayskip}{6pt plus 2pt minus 3pt}
\setlength{\belowdisplayskip}{6pt plus 2pt minus 3pt}
\setlength{\belowdisplayshortskip}{4pt plus 2pt minus 2pt}
The proof uses concavity in two steps. For fixed \(p\), we first reduce the problem to four input rules. For each of these rules, we then show that it suffices to verify~\eqref{eq:fb} at three values of \(p\).

\noindent
\emph{The induced channel:} Writing \(T=S_{i+1}\), under the conditional law of the lemma, we have
\[
p=\Pr(S_i=1),\text{ } P_{i+1}=\Pr(T=1\given Y_i).
\]
Thus, the joint distribution of $(T,Y_i)$ determines both terms on the left-hand side of~\eqref{eq:fb}.

\noindent
Since \(Y^{i-1}\) is a function of \((M,S^i,D^{i-1})\), the next state \(T\) remains fair and independent of \(S_i\) under this conditioning. Moreover, the selector \(D_i\) remains fair and independent of \((S_i,X_i,T)\). Since \(T\) is fair, the joint distribution of \((T,Y_i)\) is completely specified by the binary channel from \(T\) to \(Y_i\).

\noindent
For $t\in\{0,1\}$, the corresponding transition probabilities satisfy
\begin{align*}
q_t&:=\Pr(Y_i=1\given T=t)=\frac12\Pr(S_i=1\given T=t)
+\frac12\Pr(X_i=1\given T=t)=\frac p2+\frac12\Pr(X_i=1\given T=t),
\end{align*}
where the last equality follows from the independence
of $S_i$ and $T$.

\noindent
Since $\Pr(X_i=1\given T=t)\in[0,1]$, we have $p/2\le q_t\le(1+p)/2$ for both values of $t$. Consequently, for fixed $p$, every feedback encoder induces
a point
$$
(q_0,q_1)\in\left[\frac p2,\frac{1+p}{2}\right]^2.
$$

\noindent
\emph{Concavity in the induced channel:} For a fair bit \(T\) and a binary channel from \(T\) to \(Y_i\) specified by \(\mathbf q=(q_0,q_1)\in[0,1]^2\), define
\[
F(\mathbf q):=H(Y_i)+\mathbb E V\bigl(\Pr(T=1\given Y_i)\bigr).
\]
We claim that \(F\) is concave on \([0,1]^2\).

\noindent
Let \(J\) be a binary random variable independent of \(T\). Conditional on \(J=j\), generate \(Y_i\) from \(T\) according to the channel \(\mathbf q^{(j)}\). Averaging over \(J\) yields the mixture channel
\[
\overline{\mathbf q}
=\sum_{j=0}^1\Pr(J=j)\mathbf q^{(j)}.
\]

\noindent
Conditioning on \(J\) cannot increase the output entropy, so \(H(Y_i)\ge H(Y_i\given J)\). For the potential term, the law of iterated expectations gives
\[
\Pr(T=1\given Y_i)
=\mathbb E[\Pr(T=1\given Y_i,J)\given Y_i].
\]
Since \(V\) is concave, conditional Jensen's inequality yields
\[
\mathbb E V\bigl(\Pr(T=1\given Y_i)\bigr)
\ge
\mathbb E V\bigl(\Pr(T=1\given Y_i,J)\bigr).
\]
\noindent
Adding these inequalities and using the independence of \(T\) and \(J\), we obtain
\[
F(\overline{\mathbf q})
\ge
\sum_{j=0}^1\Pr(J=j)F(\mathbf q^{(j)}),
\]
which establishes concavity.

\noindent
\emph{Reduction to four input rules:} For fixed \(p\), the right-hand side of the one-step entropy inequality is constant. Since \(F\) is concave, its minimum over \([p/2,(1+p)/2]^2\) is attained at a corner. At each corner, \(\Pr(X_i=1\given T=t)\) is either zero or one for each \(t\in\{0,1\}\). Thus, \(X_i\) is a deterministic function of \(T\), and the four corners correspond to the input rules
\[
\begin{array}{cccc}
X_i=0,&X_i=1,&X_i=T,&X_i=1-T.
\end{array}
\]
At $i=n$, the encoder cannot observe $T=S_{n+1}$, so only channels with $q_0=q_1$ can arise. A lower bound over the entire square therefore covers this case as well. Moreover, complementing \(S_i,T,X_i,\) and \(Y_i\) preserves the channel law and replaces \(p\) and \(P_{i+1}\) by \(1-p\) and \(1-P_{i+1}\), respectively. Since binary entropy and \(V\) are symmetric about \(1/2\), both sides of the inequality remain unchanged. It therefore suffices to consider \(0\le p\le1/2\).

\noindent
\emph{Reduction to three posterior values:}
Fix one of the four input rules and write $X_i=x(T)$. For each $t\in\{0,1\}$, we have
$$
q_t(p)=\frac{p+x(t)}{2}.
$$
Thus, $\mathbf q(p)=(q_0(p),q_1(p))$ is affine in $p$. Since $F$ is concave, so is $F(\mathbf q(p))$. Moreover, $V$ is affine on each of the intervals
$[0,1/4]$ and $[1/4,1/2]$. Consequently, $F(\mathbf q(p))-g-V(p)
$ is concave on each interval. It therefore suffices to verify~\eqref{eq:fb} at $p=0,1/4,1/2$.

\noindent
\emph{Constant inputs:}
For $X_i=0$ or $X_i=1$, the output $Y_i$ is independent of $T$. Hence $P_{i+1}=1/2$ and $\E V(P_{i+1})=V(1/2)=g$, so~\eqref{eq:fb} reduces to
$$
H(Y_i)\ge V(p).
$$
The two input rules yield output entropies $h(p/2)$ and $h((1-p)/2)$, respectively. Since $p/2\le(1-p)/2\le1/2$, it suffices to show that
$$
h(p/2)\ge V(p).
$$
At $p=0$ and $p=1/4$, equality holds by construction. At $p=1/2$, expanding the binary entropies gives
\[
 h(1/4)-g=\frac{1}{16}\log_2\!\left(\frac{7^7}{3^{12}}\right)>0.
\]
This establishes~\eqref{eq:fb} for both constant inputs.

\noindent
\emph{Copying or complementing the next state:}
The remaining two rules, $X_i=T$ and $X_i=1-T$, exchange the transition probabilities $q_0$ and $q_1$. Since $T$ is fair, this exchange preserves the distribution of $Y_i$ and replaces $P_{i+1}$ by $1-P_{i+1}$. By symmetry of $V$, both rules therefore yield the same value of $F$. For $X_i=T$, define
$$
K(p):=F\left(\frac p2,\frac{1+p}{2}\right).
$$
By the preceding argument, $K$ is concave in $p$.
It remains to verify that
$$
K(p)\ge g+V(p)
$$
at $p=0,1/4,1/2$.
Figure~\ref{fig:feedback-potential} illustrates the
comparisons for the constant and nonconstant input rules.

At $p=1/2$, the rule $X_i=T$ corresponds to the first use
of the pairwise scheme in Section~\ref{sec:ach} with $u=0$.
Hence, $Y_i$ is fair and $P_{i+1}$ equals $1/4$ or $3/4$,
giving
$$
K(1/2)=1+h(1/8)=2g=g+V(1/2).
$$
By concavity of $K$,
$$
K(1/4)\ge\frac{K(0)+K(1/2)}{2}
=\frac{K(0)}{2}+g.
$$
Since $V(1/4)=h(1/8)$, it therefore suffices to show that
$$
K(0)\ge 2h(1/8).
$$
This bound also establishes the desired inequality at $p=0$,
since $2h(1/8)>g=g+V(0)$. At $p=0$, we have $S_i=0$ almost surely, so the channel law reduces to $Y_i=D_iT$. The event $Y_i=1$ has probability
$1/4$ and reveals $T=1$. Given $Y_i=0$, the three remaining
pairs $(D_i,T)$ are equally likely, and exactly one has $T=1$.
Thus, the corresponding posterior is $1/3$.

\noindent
Since $V(1)=0$ and $V$ is increasing on $[0,1/2]$, we obtain
\begin{align*}
K(0)
&=h(1/4)+\frac34 V(1/3)\ge h(1/4)+\frac34 V(1/4)>g+\frac34 h(1/8)>2h(1/8),
\end{align*}
where the first strict inequality follows from \(h(1/4)>g\), as shown above, and the last from \(g=[1+h(1/8)]/2\) and \(h(1/8)<2/3\).
This completes the proof of~\eqref{eq:fb}.
\end{proof}

\noindent
Averaging~\eqref{eq:fb} over $(M,Y^{i-1})$ yields
$$
H(Y_i\given M,Y^{i-1})
\ge g+\E V(P_i)-\E V(P_{i+1}).
$$
Since $P_1=P_{n+1}=1/2$, the potential terms cancel when we sum over $i$. The chain rule gives
\begin{align*}
H(Y^n\given M)
&\ge ng+\E V(P_1)-\E V(P_{n+1})\\
&=ng.
\end{align*}
By~\eqref{eq:fano}, $C_1^{\fb}\le 1-g$.
Together with the achievable rate in Section~\ref{sec:ach},
this establishes
$$
C_1^{\fb}=1-g=\frac{1-h(1/8)}{2}
$$
and completes the proof of Theorem~\ref{thm:capacity}. At $p=1/2$, the vertical gap between the dashed curve and $V(p)$ in Figure~\ref{fig:feedback-potential} is $h(1/4)-g$, precisely the feedback gain in~\eqref{eq:gain}.

\section*{Development of the proofs and use of AI}

Our starting point was a question left open by Shemuel et~al.~\cite{ssp}. Could the rate they achieved with one-step lookahead and feedback also be attained with one-step lookahead alone? We explored this question through a series of discussions amongst ourselves and interactions with GPT~6 and 6.2~Astra, which contributed to the development of the initial arguments for both converses.

We first established the optimality of the feedback scheme using a finite-horizon recursion for the conditional output entropy. A separate computer-assisted argument involving four consecutive channel uses gave an upper bound on the no-feedback capacity strictly below the rate achieved by Shemuel et~al.~\cite{ssp}. At this point, we had answered the question we had set out to investigate. We knew that one-step lookahead alone could not achieve the feedback rate. But could it offer \emph{any} improvement over simply ignoring the states?

The answer turned out to be no. We eventually obtained an analytical proof that ignoring the states is optimal. As we worked towards simpler proofs, we began to recognize a common structure in the two arguments. In both cases, the conditional output entropy on an individual channel use could fall below the desired bound. We could, however, account for a shortfall on one use through an excess on others. This observation led to the telescoping corrections in Sections~\ref{sec:nf} and~\ref{sec:fb}. For the feedback converse, the requirement that the entropy bound be tight on both uses of the pairwise scheme guided our choice of the potential function.

A subsequent AI-assisted review of the no-feedback converse led us to revisit a question from our earlier project notes. How much of the output history could we reveal to the encoder without affecting the proof? It turned out that the encoder could observe all but the most recent output. This observation led to the delayed-feedback result in Corollary~\ref{cor:delay}.

\noindent
Throughout this experience, something that we found particularly rewarding was how much remained to be discovered even after we had answered our original question. Therefore, we kept revisiting the arguments, checking individual steps, and sought simpler proofs and explanations throughout. We developed the examples and illustrations to convey the intuition behind the proofs. We used Codex to help check intermediate arguments, calculations, and proofs, and made extensive use of Gemini 4 Carbon in refining the exposition. The authors take responsibility for the mathematical results and the final manuscript.

\newpage
\appendix
\section{Appendix: Local entropy bound}\label{app:local}

\begin{lemma}\label{lem:local}
Let \(S,T,D,D'\) be independent fair bits. Fix a bit \(b\) and Boolean functions \(v(s)\) and \(f(s,x)\). Define
\[
 Z=\begin{cases}v(S),&D'=1,\\ b,&D'=0,\end{cases}
 \qquad
 Y=\begin{cases}f(S,T),&D=1,\\ S,&D=0.\end{cases}
\]
Let \(q=\mathbf 1\{v(0)\ne v(1)\}\) and let \(t\) be the fraction of rows \(f(s,\cdot)\) that are nonconstant. With \(a=h(1/4)\),
\[
 H(Y\given Z)\ge a+(1-a)(t-q).
\]
\end{lemma}

\begin{proof}
\setlength{\abovedisplayskip}{6pt plus 2pt minus 3pt}
\setlength{\belowdisplayskip}{6pt plus 2pt minus 3pt}
\setlength{\belowdisplayshortskip}{4pt plus 2pt minus 2pt}
If \(q=0\), then \(v\) is constant, so \(Z\) depends only on \(D'\) and is independent of \((S,Y)\). If \(q=1\), there is a unique \(s^\ast\) such that \(v(s^\ast)\ne b\). Hence
\[
 \mathbf 1\{Z\ne b\}=D'\mathbf 1\{S=s^\ast\}.
\]
Relabel \(Z\) by the indicator on the left. If \(s^\ast=0\), also complement \(S\) and \(Y\), replacing \(f(s,x)\) by \(1-f(1-s,x)\). These relabelings preserve \(t\) and \(H(Y\given Z)\), so for \(q=1\) we may take \(Z=D'S\).

For $s\in\{0,1\}$, let $u_s=\Pr(f(s,T)=1)$.
Since $T$ is fair, $u_s=1/2$ if the row $f(s,\cdot)$
is nonconstant and $u_s\in\{0,1\}$ otherwise.

For comparison, fix a row \(s\) of \(f\) and use \(X=f(s,T)\) regardless of the actual state \(S\). Since \(S\) remains fair, the output equals one with probability
\[
 r_s:=\frac14+\frac{u_s}{2}.
\]

A constant row gives $h(r_s)=a$, while a nonconstant row
gives $h(r_s)=1$. The average of the two output
entropies is therefore
\[
B:=\frac{h(r_0)+h(r_1)}{2}=a+(1-a)t.
\]
It suffices to show that \(H(Y\given Z)\ge B-(1-a)q\).

\emph{Case $q=0$.}
Under the original rule \(X=f(S,T)\), we have
$\Pr(Y=1)=(r_0+r_1)/2$. By concavity of $h$,
\[
H(Y\given Z)=h\left(\frac{r_0+r_1}{2}\right)\ge B.
\]

\emph{Case $q=1$.}
Here \(Z=D'S\). Observing \(Z=1\) reveals \(S=1\). Given \(Z=0\), the three remaining pairs \((D',S)\) are equally likely, and only one has \(S=1\). Hence \(\Pr(S=1\given Z=0)=1/3\). Given \(S=s\), the bit \(Y\) is independent of \(Z\) and equals one with probability \((s+u_s)/2\). Thus
\[
 p_0:=\Pr(Y=1\given Z=0)=\frac{1+2u_0+u_1}{6},\qquad
 p_1:=\Pr(Y=1\given Z=1)=\frac{1+u_1}{2}.
\]
Since \(\Pr(Z=1)=1/4\),
\begin{equation}\label{eq:local-mixture}
 H(Y\given Z)=\frac34 h(p_0)+\frac14 h(p_1).
\end{equation}
To recover the contribution $h(r_0)/2$ in $B$, write
\[
p_0=\frac23 r_0+\frac13\left(\frac{u_1}{2}\right).
\]
Since $(3/4)(2/3)=1/2$, applying concavity to $h(p_0)$
in~\eqref{eq:local-mixture} gives
\[
H(Y\given Z)\ge \frac12 h(r_0)
+\frac14\left[
h\left(\frac{u_1}{2}\right)
+h\left(\frac{1+u_1}{2}\right)
\right].
\]
The bracketed sum equals $1$ if $u_1\in\{0,1\}$ and
$2a$ if $u_1=1/2$. Comparing with $B$ gives
\[
B-H(Y\given Z)\le
\begin{cases}
a/2-1/4, & u_1\in\{0,1\},\\
(1-a)/2, & u_1=1/2.
\end{cases}
\]
Both expressions are at most \(1-a\) provided \(a\le5/6\). This follows from \(a=2-\tfrac34\log_2 3\) and \(3^9>2^{14}\). Hence \(H(Y\given Z)\ge B-(1-a)\), as required.
\end{proof}

\end{document}